\documentclass[aps,pra,reprint,amsmath,amssymb,superscriptaddress,longbibliography]{revtex4-2}
\usepackage{graphicx}
\setkeys{Gin}{draft=false}
\usepackage{booktabs}

\usepackage{amsthm}

\usepackage{enumitem}
\usepackage{xcolor}
\usepackage{microtype}
\usepackage{hyperref}
\hypersetup{
  colorlinks=true,
  linkcolor=blue,
  citecolor=blue,
  urlcolor=blue
}

\begin{document}

\title{When convergence tests mislead: Truncated simulations of the 127-qubit kicked-Ising circuit graded against exact values through ten steps}

\author{Roberto dos Reis}
\email{roberto.reis@northwestern.edu}
\affiliation{Department of Materials Science \& Engineering, Northwestern University, Evanston, IL 60208, USA}
\affiliation{International Institute of Nanotechnology, Northwestern University, Evanston, IL 60208, USA}
\affiliation{The NUANCE Center, Northwestern University, Evanston, IL 60208, USA}

\begin{abstract}
How reliably does agreement between simulations predict accuracy? We use numerically exact values of $\langle Z_{62}\rangle$ through ten steps of the 127-qubit kicked-Ising circuit to grade the first estimate a stopping rule would return. On a dense sequence of Pauli term caps, three successive runs agree within $0.02$ at every interior angle yet give an inaccurate answer at five of six tested depths. Starting the same sweep at $10^5$ terms gives two wrong answers and one abstention. In a separate comparison, disagreement with a tensor network using belief-propagation readout flags inaccurate Pauli grids even when both methods fail. This check also rejects some accurate estimates. We report both the fraction of estimates accepted and the fraction of accepted estimates outside tolerance. We provide the reference grids and code to evaluate other stopping rules.
\end{abstract}

\maketitle

\section{Introduction}
\label{sec:introduction}
The 127-qubit heavy-hex kicked-Ising circuit used in IBM's utility-scale experiment~\cite{kim2023evidence} raised a practical question: \textit{how much classical computation does it take to reproduce a local observable, and how does one tell when an approximation has failed?} Each Floquet step applies Clifford $RZZ$ interactions on the heavy-hex edges and an $RX$ rotation on every qubit. We examine the expectation value $\langle Z_{62}\rangle$ at 17 equally spaced angles $\theta_h\in\Theta=\{k\pi/32:k=0,\ldots,16\}$.
Exact values of $\langle Z_{62}\rangle$ on this grid have been published at $T=9$~\cite{begusic2024fast}, and closed forms are known at $T=3$ and $4$~\cite{liao2023pepo}. Other observables have exact checks at five and six steps~\cite{kim2023evidence,tindall2024efficient}. At $T=20$ the Clifford endpoints are known, but we found no public exact grid covering the interior angles. Table~\ref{tab:literature} summarizes the available checks.

Nonmonotonic convergence is well documented. Begu\v{s}i\'{c}, Gray and Chan~\cite{begusic2024fast} warned against extrapolating Heisenberg-picture results on this circuit. Gharibyan \emph{et al.}~\cite{gharibyan2025practical} proposed checking several successive coefficient thresholds and identified local minima as a source of apparent convergence. At $T=20$, increasing the Pauli weight cutoff from five to six changed the curve by at most $0.010$, yet the next increment changed it by $0.044$~\cite{kim2026pado}. Disagreement between classical approximations also arises in other experiments without exact references~\cite{barron2026observable}.

\begin{figure*}[t]
  \centering
  \includegraphics[width=\textwidth]{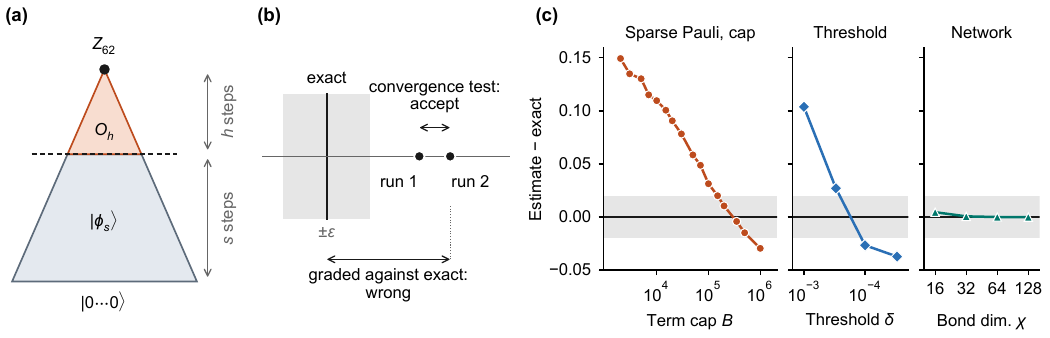}
  \caption{(a) Numerical reference. The backward light cone of $Z_{62}$ is divided into $h$ Heisenberg steps, which turn $Z_{62}$ into an operator $O_h$, and $s=T-h$ Schr\"{o}dinger steps, which prepare the state $|\phi_s\rangle$ (Section~\ref{sec:exact}). (b) A convergence test compares two runs with each other and accepts them when they agree. The exact value shows whether the accepted run is inside the tolerance $\pm\varepsilon$ (shaded). (c) Estimate minus exact value at $T=10$ and $\theta_h=7\pi/32$ as resources increase to the right. The sparse Pauli estimates, truncated by term cap $B$ or by coefficient threshold $\delta$, pass through the exact value and leave the tolerance on the other side. The belief-propagation network at bond dimension $\chi$ stays inside it. This is not the hardest angle for the network, whose largest errors at this depth are at $10\pi/32$ and $11\pi/32$ (Table~\ref{tab:bp}).}
  \label{fig:schematic}
\end{figure*}

We ask which answers users would actually return and how many of those answers would be wrong. We found no previous study grading these stopping decisions across the full sequence of depths. We supply numerically exact grids for $T=1$ through $10$ and replay resource sweeps against them (Section~\ref{sec:stopping}). Existing contraction code already accepts arbitrary depths~\cite{mixpiccode}. We also examine two other sites, a nearest-neighbor correlator and the order of commuting gates. Figure~\ref{fig:schematic} illustrates the calculation.

\begin{table*}[t]
\caption{Reference data and convergence checks in selected studies. BP denotes belief propagation and PEPO a projected entangled-pair operator.}
\label{tab:literature}
\squeezetable
\setlength{\tabcolsep}{4pt}
\renewcommand{\arraystretch}{1.1}
\raggedright
\begin{tabular}{p{0.10\textwidth}p{0.23\textwidth}p{0.25\textwidth}p{0.32\textwidth}}
\toprule
Ref. & Method & Exact values used & Evidence at greater depth \\
\midrule
\onlinecite{begusic2024fast} & Sparse Pauli, PEPS, PEPO, mixed-picture network & $\langle Z_{62}\rangle$ at $T=9$; other observables at lower depth & $T=20$: sweeps in threshold and $\chi$, retained norm, agreement between methods \\
\onlinecite{tindall2024efficient} & BP tensor-network state & other observables at $T=5$ and $6$ & $T=20$: extrapolation in $\chi$ \\
\onlinecite{liao2023pepo} & PEPO & closed forms for $\langle Z_{62}\rangle$ at $T=3$ and $4$ & $T=20$: extrapolation in $\chi$ \\
\onlinecite{park2025influence} & Influence-functional BP & $\langle Z_{62}\rangle$ at $T=9$, from Ref.\ \onlinecite{begusic2024fast} & $T=20$: sweep in bond dimension, agreement with Ref.\ \onlinecite{begusic2024fast} \\
\onlinecite{panades2026portc} & Matrix-product operator, $\chi\le8192$ & $\langle Z_{62}\rangle$ at $T=9$, from Ref.\ \onlinecite{begusic2024fast} & $T=20$: at four angles through $\chi=2048$, one through $8192$, with retained norm \\
\onlinecite{gharibyan2025practical} & Sparse Pauli, threshold & none for this circuit's $\langle Z_{62}\rangle$ & $T=12$ to $24$: protocol for apparent convergence in $\delta$ \\
\onlinecite{kim2026pado} & Sparse Pauli, weight and threshold & a 9-qubit patch & $T=20$: sweep in weight cutoff, comparison with measured data \\
\midrule
This work & Capped and threshold sparse Pauli, simple update with BP readout, MPS & $\langle Z_{62}\rangle$ at $T=1$ to $10$; $\langle Z_{53}\rangle$ and $\langle Z_{26}\rangle$ at $T=5$ to $9$, and $\langle Z_{62}Z_{63}\rangle$ at $T=5$ to $8$ & $T=20$: two methods against five published results \\
\bottomrule
\end{tabular}
\end{table*}

Let $z_B(T,\theta_h)$ denote a resource-limited prediction and $z_*(T,\theta_h)$ the ideal expectation value. We set $\varepsilon=0.02$, one percent of the full range $[-1,1]$ of a Pauli expectation. This keeps the criterion meaningful near zero. We also test other tolerances in Section~\ref{sec:convergence}. A depth is accurate on the grid only when $\max_{\theta_h\in\Theta}|z_B-z_*|\le\varepsilon$. To describe a contiguous sequence of depths, define
\begin{equation}
T_{\rm val}(B,\varepsilon)=\max\left\{t:\max_{\substack{1\le s\le t\\\theta_h\in\Theta}}|z_B(s,\theta_h)-z_*(s,\theta_h)|\le\varepsilon\right\}.
\label{eq:frontier}
\end{equation}
Only a comparison with a reference of known accuracy directly grades the returned estimate. If two approximations differ by more than $2\varepsilon$ at any angle, at least one must be inaccurate there. Their difference alone cannot identify which one.

Related approaches include lattice tensor networks~\cite{patra2024efficient}, Pauli paths~\cite{shao2024simulating}, operator networks~\cite{anand2023zne} and angular surrogates~\cite{rudolph2023lowesa}. Cost models~\cite{kechedzhi2024effective}, hosted simulations~\cite{mazumder2026benchmarking} and studies of Pauli truncation and magic~\cite{begusic2025realtime,rudolph2025paulipropagation,angrisani2025classically,zhang2025shallowmagic} address the computational resources involved.

\section{Circuit and observable}
We reproduce the heavy-hex coupling graph of the 127-qubit IBM Eagle family using Qiskit's heavy-hex topology and track $\langle Z_{62}\rangle$, the single-site observable that Ref.~\cite{kim2023evidence} measured at 20 Trotter steps; we evaluate it at shallower depths $T$ on the $\pi/32$ angle grid used in Ref.~\cite{begusic2023fast}. The circuit is motivated by the kicked transverse-field Ising Hamiltonian
\begin{equation}
H = -J \sum_{\langle i,j \rangle} Z_i Z_j + h \sum_i X_i,
\end{equation}
with one Trotter step implementing
\begin{equation}
U_\mathrm{step} = \left(\prod_i RX_i(\theta_h)\right) \left(\prod_{\langle i,j\rangle} RZZ_{ij}(\theta_J)\right),
\end{equation}
where $\theta_J=-\pi/2$ is fixed at the Clifford point. The displayed order applies $RZZ$ first and then $RX$ to a ket, using right-to-left operator composition; this is the order implemented in all three simulators (the MPS and exact circuits apply every $RZZ$ and then every $RX$ within each step, and the Heisenberg-picture Pauli propagation undoes them in reverse). Ref.~\cite{kim2023evidence} applies $RX$ before $RZZ$ within each step. For $\langle Z_q\rangle$ from $|0\cdots0\rangle$ the choice of order does not matter: the initial state is an eigenstate of every $Z_iZ_j$, so a leading $RZZ$ layer contributes only a global phase, and a trailing $RZZ$ layer commutes with $Z_q$. Both orders therefore reduce to the same sequence $RX\,(RZZ\,RX)^{T-1}$, and we confirmed numerically on a small graph that they agree to machine precision. The two Clifford endpoints $\theta_h = 0$ and $\theta_h = \pi/2$ are exactly simulable via stabilizer methods for any depth. They give exact references, but the difficulty lies in the interior of the angle sweep, where the $RX$ layer is non-Clifford.

\section{Stopping at the first agreement}
\label{sec:stopping}
At $T=10$, keeping the largest $3000$, $5000$ and $7000$ Pauli coefficients gives three estimates whose range is at most $0.01984$ at every interior angle. The last estimate has a maximum absolute error of $0.115$, nearly six times the tolerance. \textit{How often would a user who stopped at the first such agreement return an inaccurate answer?}

We replayed each resource sequence separately at each depth from $T=5$ to $10$. A window of two or three successive estimates qualifies if its range is at most $\varepsilon$ at \emph{each} of the 15 interior angles. We return the last estimate of the first qualifying window and only then compare it with the exact grid. A wrong stop exceeds $\varepsilon$ at one or more angles. If no window qualifies, the rule returns no estimate. With all 16 caps, both rules return a grid at every depth and only the $T=6$ answer is accurate (Table~\ref{tab:stops}). The tenfold schedule has just one possible three-run window. It never qualifies, so its zero wrong stops come with zero coverage.

We varied the starting cap in an exploratory analysis. Keeping all six caps from $10^5$ onward gives three correct stops, two wrong stops and one abstention with three runs. Using $10^5$, $2\times10^5$, $5\times10^5$ and $10^6$ gives four correct stops and two abstentions. Across all 14 starting points that allow a three-run window on the dense sequence, the number of wrong stops ranges from zero to six. The accompanying data include every start. These comparisons describe sensitivity to the schedule and do not establish an optimal spacing.

\begin{table*}[t]
\centering
\small
\begin{tabular}{lrrrrrr}
\toprule
 & \multicolumn{3}{c}{Two successive runs} & \multicolumn{3}{c}{Three successive runs}\\
\cmidrule(lr){2-4}\cmidrule(lr){5-7}
Schedule & Correct & Wrong & No stop & Correct & Wrong & No stop\\
\midrule
All 16 caps & 1 & 5 & 0 & 1 & 5 & 0\\
All caps from $10^4$ & 0 & 6 & 0 & 1 & 5 & 0\\
All caps from $10^5$ & 3 & 3 & 0 & 3 & 2 & 1\\
$10^5,2\times10^5,5\times10^5,10^6$ & 3 & 3 & 0 & 4 & 0 & 2\\
$10^4,5\times10^4,2\times10^5,10^6$ & 3 & 2 & 1 & 2 & 0 & 4\\
$10^4,10^5,10^6$ & 2 & 0 & 4 & 0 & 0 & 6\\
Coefficient thresholds & 4 & 1 & 1 & 3 & 0 & 3\\
Full-lattice BP & 6 & 0 & 0 & 3 & 0 & 3\\
\bottomrule
\end{tabular}
\caption{First stopping decisions for $\langle Z_{62}\rangle$ at six depths. Caps increase as in Table~\ref{tab:exact}. Coefficient thresholds decrease from $10^{-3}$ to $3\times10^{-5}$ (Table~\ref{tab:spd}). Full-lattice simple update with belief-propagation (BP) readout doubles the bond dimension from 16 to 64, continuing to 128 for $T\ge8$. The schedules reuse runs and differ in cost.}
\label{tab:stops}
\end{table*}

The protocol of Ref.~\cite{gharibyan2025practical} refines a coefficient threshold for an individual expectation value subject to a time limit. To study that decision separately, we replayed our four thresholds at each angle, ending at the last available threshold. Of 90 angle--depth cases, two-run agreement returned 86 accurate estimates and three inaccurate ones, with one abstention. Three-run agreement returned 81 accurate estimates and abstained nine times. Requiring the same window to qualify across an entire grid is a different decision, as the threshold row in Table~\ref{tab:stops} illustrates.

\subsection{Errors among accepted results and coverage}
\begin{figure*}[t]
\centering
\includegraphics[width=0.96\textwidth]{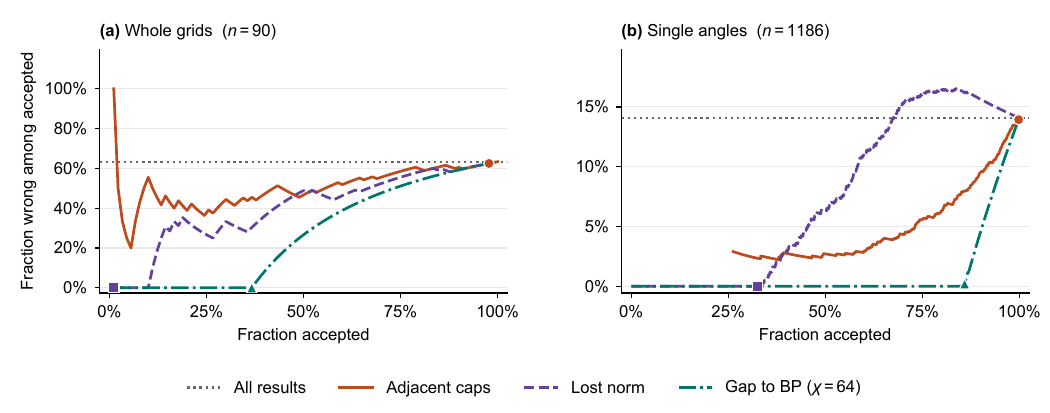}
\caption{Coverage and the fraction of accepted Pauli results whose absolute error exceeds $0.02$, for $Z_{62}$ at $T=5$ to $10$. Each curve varies the acceptance threshold on one score, admitting tied scores together. The markers use a gap of $0.02$ to the preceding cap or to light-cone BP at $\chi=64$, and a squared-norm loss of $0.01$. The dotted line gives the fraction wrong before screening. (a) Each cap except the smallest contributes one grid per depth. We take the maximum score and maximum error separately across the 15 interior angles. (b) The same comparisons by angle, restricted to loss above $10^{-9}$ in the tested run. The vertical scales differ.}
\label{fig:coverage}
\end{figure*}

Coverage is the fraction of candidates accepted. Among those accepted, we report the fraction outside tolerance. This second fraction is undefined at zero coverage. Figure~\ref{fig:coverage} compares three ways to screen the same Pauli estimates, including those a sequential rule might never reach. The scores are the gap to the preceding cap, the fraction of squared Pauli coefficient norm lost to truncation (Appendix~\ref{sec:mechanism}), and the gap to a light-cone tensor network with BP readout (Section~\ref{sec:bp}).

Each of the 15 caps with a predecessor contributes six grids. At the marked thresholds, adjacent caps agree on 88 of these 90 grids and 55 of the accepted grids are inaccurate. The lost-norm rule accepts only one grid. Agreement with BP accepts all 33 accurate grids and rejects all 57 inaccurate grids, but admits two inaccurate estimates when applied to individual angles. A discrepancy at a different angle can veto the entire grid. Section~\ref{sec:cross} examines the effect of errors in the BP calculation itself.

\section{Classical methods}
We describe the capped Pauli and matrix-product-state (MPS) simulations and the reference calculation. Section~\ref{sec:others} gives the coefficient-threshold and tensor-network comparisons.

\subsection{Sparse Pauli propagation}
In the Heisenberg picture, the observable is propagated backward through the circuit. Each Pauli string is stored in symplectic form as a 127-bit $X$ mask and $Z$ mask. The Clifford $RZZ$ gate maps Pauli strings to Pauli strings with a sign. Under the Heisenberg conjugation $P\mapsto RX^{\dagger}P\,RX$, the non-Clifford $RX$ layer mixes $Z$ and $Y$ terms according to
\begin{align}
Z &\rightarrow \cos\theta_h \, Z + \sin\theta_h \, Y, \\
Y &\rightarrow \cos\theta_h \, Y - \sin\theta_h \, Z.
\end{align}
At each truncation we merge identical strings, discard coefficients of magnitude at most $10^{-10}$ and retain at most the $B$ largest remaining magnitudes. Increasing $B$ alone leaves the coefficient cutoff in place. Recovering the untruncated expansion in general requires removing both restrictions. Appendix~\ref{sec:mechanism} bounds the error from both by the total discarded coefficient mass.

\subsection{Matrix-product-state simulation}
The MPS method uses Qiskit Aer's matrix-product-state backend with a bounded bond dimension $\chi$, for $\chi\le64$. Because the dynamics is local and the initial state is the all-zero product state, the observable $\langle Z_q \rangle$ depends only on the induced light cone around qubit $q$. This restriction is exact and shrinks the circuit considerably at early and intermediate depths (Table~\ref{tab:resources}). The MPS method is used both for the angle sweep (with two $\chi=64$ gaps described in Appendix~\ref{sec:results}) and for targeted convergence checks in the hard regime.

Appendix~\ref{sec:ground-truth} adds higher bond dimensions on the same light-cone circuits, from local Aer and from BlueQubit's hosted MPS backends, which are benchmarked against other simulators in Ref.~\cite{mazumder2026benchmarking}.

\subsection{Exact split-picture reference}
\label{sec:exact}
We compute $\langle Z_{62}\rangle$ by dividing the circuit between the two pictures, as in the mixed Schr\"{o}dinger--Heisenberg contraction of Ref.~\cite{begusic2024fast}. Writing $T=h+s$ and $U$ for one step,
\begin{equation}
\begin{aligned}
\langle Z_{62}\rangle_T&=\langle\phi_s|\,O_h\,|\phi_s\rangle,\\
O_h&=(U^{\dagger})^{h}Z_{62}\,U^{h},\qquad |\phi_s\rangle=U^{s}|0\cdots0\rangle .
\end{aligned}
\label{eq:split}
\end{equation}
The operator $O_h$ is expanded in Pauli strings with no term cap and no coefficient threshold. At interior angles it has $10$, $48$, $2{,}774$, and $2{,}146{,}564$ strings for $h=2,3,4,5$. The state $|\phi_s\rangle$ is needed only on the backward light cone of the support of $O_h$. For $T\le8$ we build it as an MPS with a bond-dimension limit of $16{,}384$, which was never reached, and a singular-value cutoff of $10^{-16}$; the largest bond dimension was $384$ at $s=3$ and $1536$ at $s=4$. Each string is then evaluated by contracting the MPS, and strings with a common prefix share the partial contraction.

Using a different split gives us a way to check the result numerically. At $T=4$ the reference agrees with a statevector calculation to $2\times10^{-12}$ and at $T=5$ with the $\chi=4096$ MPS of Appendix~\ref{sec:ground-truth} to $10^{-10}$. At $T=6$ the splits $(4,2)$ and $(3,3)$ agree within $2.3\times10^{-10}$ at all 17 angles. The split $(2,4)$ agrees within $2.5\times10^{-10}$ at $k=0$ through $3$. We used $(4,3)$ for the $T=7$ grid and checked two angles by a separate contraction described below.

At $T=8$ we computed the full grid with $(4,4)$ and repeated $k=7,8,9$ with $(5,3)$. The two splits agree within $10^{-10}$. The reference file uses $(5,3)$ at those three angles. Throughout, we use the term exact in the numerical sense. The split comparisons measure agreement at the checked points and give no uniform error guarantee at the other angles. At $T=9$ and $10$ the MPS becomes prohibitively expensive at interior angles. We use $h=3$ and evaluate each of the 48 Pauli strings by contracting a closed network of the state preparation, the string and the conjugate circuit on the relevant light cone. We use double precision without bond truncation. We search for a contraction order once for each of the 28 distinct supports at each depth~\cite{gray2021hyper} and reuse it across angles. At $T=10$ we slice the largest contractions into up to 128 parts, reducing the largest intermediate from $2^{33}$ to at most $2^{27}$ entries. The two Clifford endpoints give $1$ and $0$ at these depths. Table~\ref{tab:resources} reports costs.

At $T=7$ the $(3,4)$ tensor-network calculation agrees with the $(4,3)$ MPS result within $2\times10^{-10}$ at $k=7,8$. At $T=9$ the $(3,6)$ network agrees with the $(4,5)$ MPS within $1.2\times10^{-10}$ at $k=1$ through $4$. Across all 17 angles, the largest difference from the published exact contraction~\cite{begusic2024fast} is $1.8\times10^{-5}$ at $k=5$, outside our split checks. Finite precision may contribute, but we have not isolated the cause.

At $T=10$, $(4,6)$ agrees with $(3,7)$ within $2\times10^{-10}$ at $k=1,2$. At $k=7,8$ we also contracted $(2,8)$, using ten strings and different networks. These calculations took 24 core-hours each and agreed within $2\times10^{-15}$. The other 11 interior angles rely on $(3,7)$ alone.

At $T=3$ and $4$ our values agree to $10^{-15}$ at all 17 angles with the closed forms of Ref.~\cite{liao2023pepo}, $\cos^3\theta_h(1+\sin^2\theta_h)$ and $\cos^4\theta_h(1+2\sin^2\theta_h-3\cos^2\theta_h\sin^{10}\theta_h)$.

\section{Capped Pauli propagation}
\label{sec:caps}
We ran 16 term caps from $B=2\times10^3$ to $10^6$ at every depth and all 17 angles. Table~\ref{tab:exact} gives their errors. Through $T=4$ the untruncated expansion has at most $2{,}774$ strings and only the smallest term cap is active. From $T=5$ on no cap is within the tolerance at every depth through $T=10$, and the failures follow no simple order. The $10^5$ cap fails at $T=7$, passes at $T=8$, and fails again at $T=9$ and $10$. Caps of $2\times10^3$ to $7\times10^3$ miss the $T=5$ values by $0.036$ to $0.046$ and pass at $T=6$.

\begin{table}[!htbp]
\centering
\footnotesize
\setlength{\tabcolsep}{2.2pt}
\begin{tabular}{rcccccccc}
\toprule
 & \multicolumn{6}{c}{Max error vs.\ exact} & & \\
$B$ & $T=5$ & $6$ & $7$ & $8$ & $9$ & $10$ & $T_{\rm val}$ & $T_{\rm cons}$ \\
\midrule
$2\times10^3$ & \textbf{0.036} & 0.014 & \textbf{0.059} & \textbf{0.073} & \textbf{0.067} & \textbf{0.149} & 4 & 4 \\
$3\times10^3$ & \textbf{0.036} & 0.007 & \textbf{0.055} & \textbf{0.068} & \textbf{0.071} & \textbf{0.135} & 4 & 4 \\
$5\times10^3$ & \textbf{0.036} & 0.016 & \textbf{0.053} & \textbf{0.057} & \textbf{0.093} & \textbf{0.130} & 4 & 4 \\
$7\times10^3$ & \textbf{0.046} & 0.019 & \textbf{0.062} & \textbf{0.057} & \textbf{0.099} & \textbf{0.115} & 4 & 4 \\
$10^4$ & \textbf{0.043} & \textbf{0.022} & \textbf{0.066} & \textbf{0.050} & \textbf{0.097} & \textbf{0.110} & 4 & 4 \\
$1.5\times10^4$ & \textbf{0.032} & \textbf{0.022} & \textbf{0.065} & \textbf{0.047} & \textbf{0.097} & \textbf{0.101} & 4 & 4 \\
$2\times10^4$ & \textbf{0.024} & \textbf{0.024} & \textbf{0.065} & \textbf{0.040} & \textbf{0.095} & \textbf{0.091} & 4 & 4 \\
$3\times10^4$ & 0.010 & 0.016 & \textbf{0.055} & \textbf{0.032} & \textbf{0.089} & \textbf{0.078} & 6 & 6 \\
$5\times10^4$ & 0.014 & 0.017 & \textbf{0.050} & \textbf{0.021} & \textbf{0.079} & \textbf{0.058} & 6 & 6 \\
$7\times10^4$ & 0.006 & 0.013 & \textbf{0.042} & 0.017 & \textbf{0.070} & \textbf{0.049} & 6 & 6 \\
$10^5$ & 0.003 & 0.008 & \textbf{0.037} & 0.019 & \textbf{0.063} & \textbf{0.036} & 6 & 6 \\
$1.5\times10^5$ & 0.004 & 0.007 & \textbf{0.033} & 0.016 & \textbf{0.053} & \textbf{0.026} & 6 & 6 \\
$2\times10^5$ & 0.004 & 0.010 & \textbf{0.029} & 0.014 & \textbf{0.043} & 0.017 & 6 & 8 \\
$3.5\times10^5$ & 0.003 & 0.002 & \textbf{0.024} & 0.014 & \textbf{0.031} & 0.012 & 6 & 8 \\
$5\times10^5$ & 0.004 & 0.005 & 0.018 & 0.018 & \textbf{0.022} & 0.015 & 8 & $\ge20$ \\
$10^6$ & 0.003 & 0.004 & 0.012 & \textbf{0.022} & 0.009 & \textbf{0.030} & 7 & ref. \\
\bottomrule
\end{tabular}
\caption{Maximum error of each Pauli cap over the 17 angles, measured against the exact values; bold entries exceed $\varepsilon=0.02$. $T_{\rm val}$ is the exact-referenced validated depth of Eq.~\eqref{eq:frontier}; no cap passes every depth through $T=10$, so no entry is censored. $T_{\rm cons}$ is the same quantity with the $10^6$-term run in place of the exact value, followed to $T=20$.}
\label{tab:exact}
\end{table}

The largest cap fails at $T=8$. At $\theta_h=\pi/4$ the estimate rises from $0.4761$ at $B=10^5$ to $0.4934$ at $10^6$, moving away from the exact $0.4713$. Every tested cap from $7\times10^4$ through $5\times10^5$ passes the grid. At $T=9$ only the largest cap passes.

At $T=10$ and $\theta_h=7\pi/32$, the estimate falls as $B$ increases (Figure~\ref{fig:schematic}c). It crosses the reference $0.5459$ between $2\times10^5$ and $3.5\times10^5$. Doubling $B$ from $5\times10^5$ to $10^6$ then doubles the absolute error and takes the result outside tolerance.

The last column of Table~\ref{tab:exact} shows what the $10^6$-term run would have said in place of the exact values. Up to $B=1.5\times10^5$ the depth of agreement with it equals the validated depth. Above that it is too large. The caps $2\times10^5$ and $3.5\times10^5$ agree with the $10^6$-term run through $T=8$ but miss the exact values at $T=7$, where that run is itself $0.012$ too low at its worst angle and the smaller caps err in the same direction. The $5\times10^5$ cap agrees with it through $T=20$ and is outside the tolerance at $T=9$.

\section{Other methods on the same scale}
\label{sec:others}
\begin{table}[!htbp]
\centering
\footnotesize
\setlength{\tabcolsep}{3pt}
\begin{tabular}{llc}
\toprule
Method & Setting & Max error \\
\midrule
MIX TN~\cite{begusic2024fast} & $\chi\le128$ & 0.0008 \\
PEPO~\cite{begusic2024fast} & $\chi\le128$ & 0.0011 \\
PEPS~\cite{begusic2024fast} & $\chi\le320$ & 0.0014 \\
SPD~\cite{begusic2024fast} & $\delta=2^{-16}$--$2^{-22}$ & 0.0042 \\
\midrule
Sparse Pauli, top $B$ & $B=10^6$ & 0.0088 \\
 & $B=5\times10^5$ & \textbf{0.022} \\
 & $B=10^5$ & \textbf{0.063} \\
MPS (Aer) & $\chi=64$ & \textbf{0.307} \\
\bottomrule
\end{tabular}
\caption{Maximum error over the angle grid at $T=9$ for the published results of Ref.~\cite{begusic2024fast} (top) and for tiers of this work (bottom); SPD is sparse Pauli dynamics with coefficient threshold $\delta$. All are measured against the exact values of Section~\ref{sec:exact}, which differ from those released with that reference by at most $1.8\times10^{-5}$, well below every entry; bold entries exceed $\varepsilon=0.02$. The $\chi=64$ maximum is over its 14 completed angles.}
\label{tab:others}
\end{table}

Table~\ref{tab:others} scores four published approximations~\cite{begusic2024fast} against our $T=9$ grid alongside the capped and MPS estimates. All four published curves are within $0.005$ at every angle. For comparison, only the largest cap meets our tolerance of $0.02$. Other studies report errors against the earlier exact grid. Influence-functional BP reaches maximum error below $6\times10^{-4}$ at bond dimension 32~\cite{park2025influence}. With randomized operator compression, the error at $\pi/4$ falls from $0.013$ to $0.0036$ as the bond dimension rises from 1024 to 8192~\cite{panades2026portc}.

For a comparison at all six depths we ran the unmodified sparse Pauli dynamics code of Refs.~\cite{begusic2023fast,spdcode} at four coefficient thresholds $\delta$ (Table~\ref{tab:spd}). It absorbs the Clifford part of each rotation into the observable, leaving rotation angles of magnitude at most $\pi/4$, and truncates by coefficient magnitude without a term cap.

Through $T=9$, $\delta=10^{-4}$ meets the tolerance in $1.7$ core-hours, while the million-term cap takes $1.4$ core-hours and fails at $T=8$. At $\delta=3\times10^{-4}$ the threshold code ends with at most a million operators and has larger errors than that cap at four of six depths. Implementation, rotation rewriting and truncation all differ. Timings on the shared workstation are approximate to a factor of two.

At $T=10$ none of the four thresholds passes. At $7\pi/32$ the estimates fall from $0.6497$ to $0.5729$, $0.5192$ and $0.5085$, crossing the reference just as the capped estimates do. The tightest run costs 20 core-hours at this depth alone. It has a larger maximum error than either of the previous two runs. This limit of our sweep leaves open what happens at smaller thresholds.

\begin{table}[!htbp]
\centering
\scriptsize
\setlength{\tabcolsep}{2pt}
\begin{tabular}{llcccccc}
\toprule
Setting & Ops. & $T=5$ & $6$ & $7$ & $8$ & $9$ & $10$ \\
\midrule
$\delta=10^{-3}$ & $1.3\times10^5$ & 0.019 & 0.017 & \textbf{0.059} & \textbf{0.034} & \textbf{0.102} & \textbf{0.104} \\
$\delta=3\times10^{-4}$ & $1.0\times10^6$ & 0.0071 & 0.0073 & \textbf{0.021} & 0.016 & \textbf{0.056} & \textbf{0.029} \\
$\delta=10^{-4}$ & $1.1\times10^7$ & 0.0025 & 0.0038 & 0.0074 & 0.019 & 0.016 & \textbf{0.027} \\
$\delta=3\times10^{-5}$ & $8.3\times10^7$ & 0.0005 & 0.0016 & 0.0042 & 0.0088 & 0.012 & \textbf{0.037} \\
\midrule
$B=10^5$ & $B$ & 0.0030 & 0.0085 & \textbf{0.037} & 0.019 & \textbf{0.063} & \textbf{0.036} \\
$B=5\times10^5$ & $B$ & 0.0038 & 0.0046 & 0.018 & 0.018 & \textbf{0.022} & 0.015 \\
$B=10^6$ & $B$ & 0.0029 & 0.0043 & 0.012 & \textbf{0.022} & 0.0088 & \textbf{0.030} \\
\bottomrule
\end{tabular}
\caption{Maximum error over the 17 angles against the exact values at $T=5$ to $10$. Top: the sparse Pauli dynamics code of Refs.~\cite{begusic2023fast,spdcode}, run for this work at coefficient threshold $\delta$; ``Ops.'' is the largest number of Pauli operators left at the end of any run. Bottom: three of our caps, for which that number is the cap. Bold entries exceed $\varepsilon=0.02$.}
\label{tab:spd}
\end{table}

The two codes share this overshoot at $k=7$ and $8$, where the independent splits at $T=10$ agree within $2\times10^{-15}$ (Section~\ref{sec:exact}). A similar crossing occurs at $T=9$ and $\pi/4$, where tightening $\delta$ from $10^{-4}$ to $3\times10^{-5}$ changes the signed error from $+0.0007$ to $-0.012$.

\subsection{Simple update with belief-propagation readout}
\label{sec:bp}
We evolve a tensor network with one tensor per qubit and one bond per heavy-hex edge. After each $RZZ$ gate, a simple update truncates the affected bond to at most $\chi$ values using the neighboring bond weights as an approximate environment. At measurement we iterate belief-propagation (BP) messages on the norm network and use the resulting environment for the expectation value. Throughout, BP denotes this implementation unless we specify a published method.

Tindall \emph{et al.}~\cite{tindall2024efficient} also use BP to restore the gauge after every Trotter step and report that this matters at long times. Our implementation does not feed the messages back into the evolving tensors. Our results therefore describe simple update with BP readout. Bond truncation and the tree approximation in the measurement environment can both introduce error.

\begin{table}[!htbp]
\centering
\scriptsize
\setlength{\tabcolsep}{2.5pt}
\begin{tabular}{lccccccc}
\toprule
$\chi$ & $T=5$ & $6$ & $7$ & $8$ & $9$ & $10$ & Core-h \\
\midrule
$16$ & $<10^{-10}$ & 0.020 & \textbf{0.022} & \textbf{0.049} & \textbf{0.087} & \textbf{0.094} & 0.03 \\
$32$ & $<10^{-10}$ & $<10^{-10}$ & 0.0085 & 0.013 & \textbf{0.031} & \textbf{0.042} & 0.24 \\
$64$ & $<10^{-10}$ & $<10^{-10}$ & $2\times10^{-5}$ & 0.0047 & 0.0094 & 0.016 & 2.4 \\
$128$ & -- & -- & -- & $8\times10^{-5}$ & 0.0020 & 0.0052 & 15 \\
\bottomrule
\end{tabular}
\caption{Maximum error over the 17 angles against the exact values for the belief-propagation tensor-network state of Section~\ref{sec:bp} at bond dimension $\chi$, with the cost of the whole grid through $T=10$ on single cores. Bold entries exceed $\varepsilon=0.02$. The bonds are untruncated while $2^{T-1}\le\chi$. The $\chi=128$ row covers the 15 interior angles and was measured from $T=8$.}
\label{tab:bp}
\end{table}

On the full lattice the maximum error decreases as $\chi$ doubles (Table~\ref{tab:bp}). At $\chi=64$ every depth through $T=10$ meets the tolerance. At $T=10$ the largest errors occur at $10\pi/32$ and $11\pi/32$. At $10\pi/32$, the four bond dimensions give $0.194$, $0.141$, $0.116$ and $0.103$ against $0.0996$.

To isolate the measurement error we also ran without bond truncation. For $2^{T-1}\le\chi$ the full-lattice runs already meet that condition. At $T=9$ and $10$ we restricted the evolution to the backward light cone to fit the bonds in memory. The maximum errors were $7\times10^{-5}$ on the full $T=9$ grid and $2\times10^{-4}$ at the seven angles tested at $T=10$ ($k=6$ through $12$). Both maxima occur at $k=9$.

\section{Other observables and gate order}
\label{sec:qubits}

To see how much the results depend on $\langle Z_{62}\rangle$ we repeated the test through $T=9$ on two other single-site observables: $\langle Z_{53}\rangle$, on a two-neighbor qubit that bridges two rows in the middle of the lattice, and $\langle Z_{26}\rangle$, on a three-neighbor qubit in the second row from the edge. Within nine steps the light cone of qubit 62 holds 81 qubits, that of qubit 53 holds 69, and that of qubit 26 holds 62.

The exact values come from the tensor-network contraction of Section~\ref{sec:exact} with three Heisenberg steps, at the 15 interior angles and at $T=5$ to $9$; at the two Clifford angles every method is exact. We did not repeat the calculations for them using a second split. The check we have is the untruncated tensor-network state of Section~\ref{sec:bp}, a separate calculation, which agrees with them to $10^{-15}$ at $T=5$ and $6$ on both qubits and to $6\times10^{-4}$ through $T=9$.

\begin{table*}[t]
\centering
\small
\begin{tabular}{llccccc}
\toprule
 & Method & $T=5$ & $6$ & $7$ & $8$ & $9$ \\
\midrule
$Z_{62}$ & Cap $10^5$ & 0.0030 & 0.0085 & \textbf{0.037} & 0.019 & \textbf{0.063} \\
 & Cap $10^6$ & 0.0029 & 0.0043 & 0.012 & \textbf{0.022} & 0.0088 \\
 & Threshold $10^{-4}$ & 0.0025 & 0.0038 & 0.0074 & 0.019 & 0.016 \\
 & Network, $\chi=64$ & $<10^{-10}$ & $<10^{-10}$ & $2\times10^{-5}$ & 0.017 & 0.0056 \\
 & Network, untruncated & $<10^{-10}$ & $<10^{-10}$ & $2\times10^{-5}$ & $8\times10^{-5}$ & $7\times10^{-5}$ \\
\midrule
$Z_{53}$ & Cap $10^5$ & 0.0063 & 0.0069 & 0.014 & \textbf{0.041} & \textbf{0.029} \\
 & Cap $10^6$ & 0.0013 & 0.0070 & 0.0052 & 0.011 & \textbf{0.021} \\
 & Threshold $10^{-4}$ & 0.0014 & 0.0062 & 0.0058 & 0.017 & 0.014 \\
 & Network, $\chi=64$ & $<10^{-10}$ & $<10^{-10}$ & $1\times10^{-4}$ & 0.012 & 0.0026 \\
 & Network, untruncated & $<10^{-10}$ & $<10^{-10}$ & $1\times10^{-4}$ & $1\times10^{-4}$ & $3\times10^{-4}$ \\
\midrule
$Z_{26}$ & Cap $10^5$ & 0.0041 & 0.011 & \textbf{0.042} & 0.019 & \textbf{0.086} \\
 & Cap $10^6$ & 0.0029 & 0.0041 & 0.014 & \textbf{0.027} & \textbf{0.020} \\
 & Threshold $10^{-4}$ & 0.0025 & 0.0045 & 0.0072 & \textbf{0.025} & \textbf{0.024} \\
 & Network, $\chi=64$ & $<10^{-10}$ & $<10^{-10}$ & $5\times10^{-5}$ & 0.017 & 0.0037 \\
 & Network, untruncated & $<10^{-10}$ & $<10^{-10}$ & $5\times10^{-5}$ & $6\times10^{-5}$ & $6\times10^{-4}$ \\
\bottomrule
\end{tabular}
\caption{Maximum error over the 17 angles against exact values for three single-site observables. The caps are our sparse Pauli propagation, the threshold is the code of Refs.~\cite{begusic2023fast,spdcode}, and the network is the belief-propagation tensor-network state of Section~\ref{sec:bp}, run here on the backward light cone of the measured qubit. Bold entries exceed $\varepsilon=0.02$; the $10^6$ cap at $T=9$ is at $0.0205$ on $Z_{53}$ and $0.0203$ on $Z_{26}$.}
\label{tab:qubits}
\end{table*}

Table~\ref{tab:qubits} gives the result. The validated depth of a Pauli budget changes with the qubit. The $10^5$ cap holds through $T=6$ on qubits 62 and 26 and through $T=7$ on qubit 53. The $10^6$ cap holds through $T=7$ on qubits 62 and 26 and through $T=8$ on qubit 53. The threshold code at $\delta=10^{-4}$, which is inside the tolerance at every depth through $T=9$ on qubits 62 and 53, is outside it on qubit 26 at $T=8$ and $T=9$, with errors of $0.025$ and $0.024$. Qubit 26 has the smallest light cone of the three and has the largest error in all three Pauli runs, so the number of qubits an observable can reach is a poor guide to how hard it is for these methods.

The irregularity in depth is also there on every qubit. The $10^5$ cap fails at $T=7$ and passes at $T=8$ on qubits 62 and 26, and the $10^6$ cap fails at $T=8$ and passes at $T=9$ on qubit 62. A depth of validity measured on one observable should not be carried over to another, even a one-body observable on the same lattice.

In these light-cone runs the tensor-network state is inside the tolerance on all three qubits at every depth, at $\chi=32$, $64$, and $128$ as well as untruncated. Its loop error at $T=9$ is larger away from qubit 62, $3\times10^{-4}$ and $6\times10^{-4}$ against $7\times10^{-5}$, and still thirty times below the tolerance. Its error varies irregularly with the bond dimension. At $\chi=64$ the largest error on each qubit comes at $T=8$, the first depth at which that bond dimension truncates, at $15\pi/32$ next to the Clifford angle, and it is three to five times the error at $T=9$. On qubit 62 the light-cone run at $\chi=128$ and $T=10$ is off by $0.014$ at the same angle, twice the $0.0071$ of $\chi=64$ and nearly three times the $0.0052$ of the full-lattice run of Table~\ref{tab:bp} at the same bond dimension. We next test whether the order of the local updates explains these irregularities.

The light-cone runs are cheap. The grids for qubit 62 from $T=5$ to $10$ took $2$ core-minutes at $\chi=32$, with a largest error of $0.017$, and $10$ core-minutes at $\chi=64$.

\subsection{Does the order of commuting gates matter?}
\label{sec:order}
All $RZZ$ gates in one layer commute, but simple update truncates a bond after each gate. To isolate the effect of this ordering, we evolved the light cone of site 62 with the edges sorted lexicographically, in reverse order, or alternating between the two from layer to layer (forward at $t=2$, the first nontrivial layer). We held the order of the tensor indices and BP messages fixed. A fourth run reversed only the message updates. We chose $k=14,15$ near the irregularity and $k=10$ for comparison, with $\theta_h=k\pi/32$, $T=7$ to $10$ and $\chi=32,64$.

Across these 24 cases, reversing only the message updates moved the expectation by less than $10^{-12}$. Changing gate order shifted it by more than $0.001$ in 10 cases. The largest spread occurred at $T=8$, $k=15$, $\chi=32$, where the absolute error was $0.0142$ in forward order, $0.0028$ in reverse and $0.0068$ with alternating order. Reversal could also increase the error, from $0.00042$ to $0.00234$ at $T=10$, $k=14$, $\chi=64$. At $T=8$, $k=15$, $\chi=64$ all three orders gave an error of about $0.0167$. Thus the ordering of local truncations matters in some cases, but the near-endpoint error at $\chi=64$ persists across schedules. None of the sampled schedules changed the verdict at tolerance $0.02$.

\subsection{A nearest-neighbor correlator}
\label{sec:pair}
To change the operator while retaining the central site, we measured $\langle Z_{62}Z_{63}\rangle$ on a heavy-hex edge. We contracted the full double layer of its backward light cone with both $Z$ insertions ($h=0$), without truncation, at all 17 angles for $T=5$ to $8$. For $T=5,6$ we checked all 34 values by propagating the product back three steps and evaluating the resulting Pauli sum on an untruncated MPS. The largest absolute difference was below $10^{-10}$. For BP we contracted the two site tensors across their shared bond and used incoming messages on the remaining bonds. This gives the joint expectation, including correlations between the two spins.

\begin{table}[!htbp]
\centering
\small
\setlength{\tabcolsep}{3pt}
\begin{tabular}{lrrrr}
\toprule
Setting & $T=5$ & $6$ & $7$ & $8$\\
\midrule
$B=2000$ & \textbf{.0226} & \textbf{.0270} & \textbf{.0744} & \textbf{.0257}\\
$B=10^4$ & .0109 & .0076 & \textbf{.0452} & \textbf{.0268}\\
$B=5\times10^4$ & .0080 & .0137 & \textbf{.0319} & \textbf{.0365}\\
$B=10^5$ & .0050 & .0163 & \textbf{.0240} & \textbf{.0339}\\
BP $\chi=32$ & $<10^{-10}$ & $<10^{-10}$ & .0023 & .0041\\
BP $\chi=64$ & $<10^{-10}$ & $<10^{-10}$ & .00002 & .00058\\
\bottomrule
\end{tabular}
\caption{Maximum absolute error over 17 angles for $\langle Z_{62}Z_{63}\rangle$. Bold entries exceed $0.02$. Both BP runs use the light cone of the pair.}
\label{tab:pair}
\end{table}

All four caps miss the tolerance at $T=7$ and $8$ (Table~\ref{tab:pair}). At $T=8$ even the direction of improvement depends on the observable. Raising the cap from $2000$ to $10^5$ reduces the maximum error on $Z_{62}$ from $0.074$ to $0.019$ but increases the error on the pair from $0.026$ to $0.034$.

\section{Which comparisons predict accuracy?}
\label{sec:convergence}
Section~\ref{sec:stopping} followed the first agreement on each sequence. Here we examine all pairs, including comparisons that a stopping rule would skip. A pair agrees if its maximum gap over the 15 interior angles is at most $\varepsilon$. We grade the larger run against the exact grid.

\begin{table}[!htbp]
\centering
\footnotesize
\setlength{\tabcolsep}{2.6pt}
\begin{tabular}{lcccccccc}
\toprule
 & \multicolumn{4}{c}{Whole grid} & \multicolumn{4}{c}{Single angles} \\
 & & & \multicolumn{2}{c}{Accepted} & & & \multicolumn{2}{c}{Accepted} \\
 & Tests & Out & All & Out & Tests & Out & All & Out \\
\midrule
\multicolumn{9}{l}{\emph{Agreement of two caps, by their ratio}} \\
$1$--$2$ & 84 & 55 & 82 & 53 & 1112 & 165 & 1110 & 163 \\
$2$--$5$ & 186 & 114 & 116 & 64 & 2440 & 315 & 2319 & 243 \\
$5$--$10$ & 114 & 63 & 41 & 17 & 1477 & 160 & 1305 & 84 \\
$10$--$50$ & 210 & 92 & 48 & 11 & 2691 & 221 & 2241 & 89 \\
$50$--$500$ & 126 & 40 & 19 & 0 & 1572 & 71 & 1205 & 25 \\
\midrule
\multicolumn{9}{l}{\emph{Lost norm of one run}} \\
$\lambda\le0.01$ & 96 & 62 & 1 & 0 & 1270 & 188 & 409 & 0 \\
\bottomrule
\end{tabular}
\caption{Two acceptance rules for capped Pauli propagation of $Z_{62}$, graded against the exact values at $T=5$ to $10$. ``Out'' counts results whose error exceeds $\varepsilon=0.02$, first among all tests and then among the accepted ones. For the agreement test every pair of the 16 caps is compared, and the result graded is that of the larger cap; a ratio on a class boundary belongs to the higher class. For the lost-norm rule each run is graded once. The whole-grid columns require the rule to hold at all 15 interior angles. The single-angle columns take each angle separately and leave out angles where truncation removed less than $10^{-9}$ of the squared norm. The pairs share runs and are not independent.}
\label{tab:convergence}
\end{table}

For capped Pauli propagation the fraction of wrong acceptances varies with cap ratio (Table~\ref{tab:convergence}). The number to compare with is the share of larger runs that are wrong whether or not they are accepted. When the caps differ by less than a factor of two, $65\%$ of the accepted runs are outside the tolerance, and so are $65\%$ of all the larger runs, so agreement adds nothing. At ratios from 2 to 5 the two shares are $55\%$ and $61\%$. At ratios from 5 to 10 they are $41\%$ and $55\%$: agreement helps, and 17 of 41 acceptances are still wrong. (Moving pairs whose ratio is exactly 5 or 10 to the lower class makes this 12 of 33.) At ratios of at least 50 all 19 acceptances were correct, but they came from just one depth (Table~\ref{tab:bydepth}). Neighboring caps often err in the same direction and by similar amounts (Section~\ref{sec:caps}), and their difference cannot show an error they share.

Taken one angle at a time the test is wrong less often, mostly because most single-angle results are inside the tolerance to begin with. At ratios from 5 to 10, $6.4\%$ of the accepted results are outside, against $10.8\%$ of all of them. At ratios of at least 50 it still accepts 25 wrong results.

In practice one often asks for several runs in a row to agree; the protocol of Ref.~\cite{gharibyan2025practical} uses three. We repeated the count for every set of three caps. With steps of a factor of 2 to 5 between them, all three agree on the whole grid in 95 of 348 cases and the largest is wrong in 39 of those. The outer two alone agree in 106 cases and mislead in 41, so on the whole grid the third run helps mainly by widening the range of caps. On single angles the middle run does catch some failures: with steps of 5 to 10, 19 of 1028 acceptances are wrong, against 32 of 1048 for the outer two.

The other methods do better. For the threshold code, 10 of 18 tests between neighboring thresholds accept and one is wrong: at $T=10$ the runs at $10^{-4}$ and $3\times10^{-5}$ differ by $0.011$, and the second is off by $0.037$. For the tensor-network state no test between neighboring bond dimensions was wrong to accept on any of the three qubits, in 40 acceptances. These are doublings of $\chi$ on a method that is inside the tolerance at most of these depths, which leaves few chances for a wrong acceptance, so we read this as an absence of counterexamples.

The test can also err in the other direction. For the threshold code and the full-lattice tensor network it rejected seven runs that were inside the tolerance. A large gap can come from the smaller run alone. The same happens with MPS at $T=5$ (Appendix~\ref{sec:results}), and two MPS implementations that agree to $0.0012$ at $T=6$ are both about $0.01$ from the exact result (Appendix~\ref{sec:ground-truth}).

Two diagnostics need no second run (Appendix~\ref{sec:mechanism}). The discarded coefficient mass is a rigorous bound on the error and too loose to certify anything beyond $T=4$. The lost fraction $\lambda$ of the squared operator norm is more useful. On qubit 62, accepting a result only when $\lambda\le0.01$ admits none of the 188 single-angle results outside the tolerance.

That limit was chosen on qubit 62 after seeing the errors, so we tested it on the two qubits of Section~\ref{sec:qubits}, where it was not fitted. Over the caps $10^5$ and $10^6$ at $T=5$ to $9$ there are 251 single-angle results with active truncation, and 15 of them are outside the tolerance. The rule accepts 104, none of them outside, with a largest accepted error of $0.0094$. The smallest $\lambda$ among the failures is $0.021$ on qubit 53 and $0.034$ on qubit 26. On the 122 of these results that belong to the $10^6$ cap, agreement with the $10^5$ cap accepts 113, two of them wrong, and the lost norm accepts 57, none wrong.

The low observed failure rate comes at a cost in coverage. On qubit 62 it accepts 409 of 1270 single-angle results and rejects 673 that were inside the tolerance. As a test of a whole angle grid it is almost useless: it accepts one run of 96 on qubit 62 and one of 20 on the other two. To separate strictness from skill we let both rules accept the same number of the same results, those with the smallest $\lambda$ or the smallest difference between the two runs. For caps a factor of 5 to 10 apart, at the 505 single-angle results that the $1\%$ limit accepts, the lost norm admits no failure and agreement admits 2. At the 1305 that agreement within $\varepsilon$ accepts, the order reverses: agreement admits 84 failures and the lost norm 160. On whole grids, at 41 acceptances each, agreement admits 17 and the lost norm 8.

Both rules depend on the tolerance. At $\varepsilon=0.01$ the $1\%$ limit admits 18 failures in its 409 acceptances, so a tighter tolerance needs a tighter limit. At $\varepsilon=0.05$ it admits none, and agreement on the whole grid between caps less than a factor of five apart is uninformative: 88 of 269 accepted runs are wrong, against 88 of all 270.

\subsection{Dependence on depth}

The pooled counts also hide a strong dependence on depth (Table~\ref{tab:bydepth}). At $T=6$ only 15 of 109 accepted pairs mislead, compared with 28 of 29 at $T=9$. All 19 agreements at ratios of at least 50 occur at $T=6$ and involve just six distinct larger caps. Every larger run in this group at that depth is accurate even before testing for agreement. At depths where some larger runs in this group fail, the test accepts nothing. These data therefore give no basis for recommending a minimum cap ratio.

\begin{table}[!htbp]
\centering
\small
\setlength{\tabcolsep}{4pt}
\begin{tabular}{rrrrrr}
\toprule
& \multicolumn{3}{c}{All 120 pairs} & \multicolumn{2}{c}{Ratio $\ge50$}\\
\cmidrule(lr){2-4}\cmidrule(lr){5-6}
$T$ & Out & Accept & Wrong & Out & Accept\\
\midrule
5 & 21 & 54 & 16 & 0 & 0\\
6 & 15 & 109 & 15 & 0 & 19\\
7 & 91 & 60 & 54 & 9 & 0\\
8 & 51 & 37 & 18 & 7 & 0\\
9 & 105 & 29 & 28 & 14 & 0\\
10 & 81 & 17 & 14 & 10 & 0\\
\bottomrule
\end{tabular}
\caption{Whole-grid pair tests by depth for $Z_{62}$. Out counts comparisons with an inaccurate larger run, Accept counts agreements and Wrong counts agreements with an inaccurate larger run. The final columns restrict the same counts to 21 widely spaced pairs per depth.}
\label{tab:bydepth}
\end{table}

\subsection{Agreement across methods}
\label{sec:cross}
We now check each capped Pauli grid against the light-cone BP estimate. As in Figure~\ref{fig:coverage}, we accept the Pauli grid if the maximum absolute difference is at most $\varepsilon$. Including the smallest cap gives 96 decisions on qubit 62 and ten each on qubits 53 and 26. These 116 decisions reuse just 16 distinct BP grids per bond dimension.

At $\varepsilon=0.02$ and $\chi=64$, agreement accepted all 47 accurate grids and rejected all 69 inaccurate ones. The counts were the same at $\chi=128$. At $\chi=32$ there were two false rejections on qubit 62 and two false acceptances at $T=9$ for the $10^6$ cap on qubits 53 and 26. At $\varepsilon=0.015$ the $\chi=64$ comparison rejected two accurate grids out of 35, with no false acceptances. The perfect classification at the original tolerance is descriptive. BP itself passes every single-site grid at that tolerance, so using BP alone would already have met the accuracy target.

\begin{table}[!htbp]
\centering
\small
\begin{tabular}{rrrrr}
\toprule
$\chi$ & Both fail & Accepted & Wrong & Missed\\
\midrule
16 & 52 & 13 & 0 & 21\\
32 & 28 & 23 & 0 & 11\\
64 & 0 & 34 & 0 & 0\\
\bottomrule
\end{tabular}
\caption{Full-lattice BP check on the same 96 Pauli grids of $Z_{62}$ at each $\chi$. ``Both fail'' counts grids where both methods exceed $0.02$, possibly at different angles. ``Wrong'' counts inaccurate Pauli grids accepted. ``Missed'' counts accurate Pauli grids rejected. Each row reuses six BP grids.}
\label{tab:fullcheck}
\end{table}

We repeated the comparison using full-lattice BP to examine cases in which both methods fail (Table~\ref{tab:fullcheck}). At $\chi=16$ both methods miss the tolerance on 52 grids. They disagree beyond tolerance on all 52, but the check also rejects 21 of the 34 accurate Pauli grids. Increasing $\chi$ to 32 retains 23 accurate grids without admitting an inaccurate one. Thus zero false acceptances can coincide with substantial losses in coverage. These exploratory comparisons share simulations across caps.

We applied the same test separately to the 16 correlator grids in Table~\ref{tab:pair}. At $\varepsilon=0.02$, both $\chi=32$ and $64$ accepted the six accurate Pauli grids and rejected the other ten. Among 217 individual correlator estimates with active truncation, the $1\%$ lost-norm rule accepted 63 and none exceeded tolerance. It rejected 133 accurate estimates. These checks extend the comparison to one edge, with BP again inside the tolerance throughout.

\section{Twenty steps}
\label{sec:twenty}
At $T=20$ we compare five released estimates of $\langle Z_{62}\rangle$ on our grid. Four come from Ref.~\cite{begusic2024fast} (MIX, PEPO, PEPS and sparse Pauli dynamics). The fifth is the extrapolation in bond dimension from Ref.~\cite{tindall2024efficient}, interpolated to our angles. Their spread exceeds $0.02$ at $k=6,7,9,10$ and reaches $0.047$. The MIX, PEPO and extrapolated BP values remain within $0.010$ of one another.

Other studies extend the range of available approximations. Broers \emph{et al.}~\cite{broers2026orqa} reach a Pauli threshold of $10^{-6}$ and Orfi \emph{et al.}~\cite{orfi2026scalable} reach $7.5\times10^{-7}$ at $\pi/4$. Hagan~\cite{hagan2026gpu} compares CPU and GPU implementations on this circuit. Thresholds alone do not equate computational work or accuracy across implementations. Manabe and Pan~\cite{manabe2026ct} use MIX as an approximate reference for their boundary-MPS calculation. Our numerical comparisons below refer to the five datasets in Table~\ref{tab:twenty}.

\begin{table*}[t]
\centering
\small
\begin{tabular}{rcccccccccc}
\toprule
 & \multicolumn{5}{c}{Published} & \multicolumn{2}{c}{Pauli cap} & \multicolumn{3}{c}{Network} \\
$32\theta_h/\pi$ & MIX & PEPO & PEPS & SPD & BP, $\chi\to\infty$ & $5\times10^5$ & $10^6$ & $\chi=32$ & $\chi=64$ & $\chi=128$ \\
\midrule
$4$ & 0.849 & 0.850 & 0.850 & 0.853 & 0.854 & 0.840 & 0.841 & 0.854 & 0.854 & 0.854 \\
$5$ & 0.797 & 0.796 & 0.794 & 0.805 & 0.799 & 0.746 & 0.742 & 0.799 & 0.799 & 0.799 \\
$6$ & 0.681 & 0.686 & 0.680 & 0.713 & 0.685 & 0.500 & 0.507 & 0.690 & 0.686 & 0.685 \\
$7$ & 0.511 & 0.518 & 0.509 & 0.537 & 0.512 & 0.230 & 0.234 & 0.561 & 0.530 & 0.518 \\
$8$ & 0.269 & 0.265 & 0.255 & 0.265 & 0.260 & 0.164 & 0.155 & 0.404 & 0.340 & 0.304 \\
$9$ & 0.094 & 0.092 & 0.049 & 0.084 & 0.096 & 0.081 & 0.079 & 0.300 & 0.216 & 0.167 \\
$10$ & 0.016 & 0.017 & 0.001 & 0.017 & 0.026 & 0.017 & 0.017 & 0.222 & 0.145 & 0.091 \\
$11$ & 0.001 & 0.001 & 0.000 & 0.001 & 0.002 & 0.001 & 0.001 & 0.147 & 0.115 & 0.054 \\
$12$ & 0.000 & 0.000 & 0.000 & 0.000 & $-$0.006 & 0.000 & 0.000 & 0.081 & 0.083 & 0.042 \\
$13$ & 0.000 & 0.000 & 0.000 & 0.000 & $-$0.007 & 0.000 & 0.000 & 0.093 & 0.048 & -- \\
$14$ & 0.000 & 0.000 & 0.000 & 0.000 & $-$0.002 & 0.000 & 0.000 & 0.028 & 0.025 & -- \\
\bottomrule
\end{tabular}
\caption{Estimates of $\langle Z_{62}\rangle$ at $T=20$. None is exact. The first four columns are from Ref.~\cite{begusic2024fast} and the fifth from Ref.~\cite{tindall2024efficient}, interpolated to our angles; the last five are runs of this work. The $\chi=128$ network was run only at the nine angles $4\pi/32$ to $12\pi/32$. At the angles not shown, the other columns agree to within $0.003$.}
\label{tab:twenty}
\end{table*}

The two largest caps agree within $0.009$ on the full grid. At $7\pi/32$ they give $0.230$ and $0.234$, far from the range $0.509$ to $0.537$ of the five comparison curves. The discrepancy suggests a shared error in the capped estimates. At this angle the million-term run had already lost $14.5\%$ of its squared norm by $T=10$. The threshold protocol of Ref.~\cite{gharibyan2025practical} also remained undecided at nearby angles $0.6$ and $0.7$ with a tolerance of $0.01$ and a ten-hour limit per run.

Our full-lattice network at $\chi=64$ exceeds the five comparison curves by up to $0.12$ between $k=8$ and $14$. At $\chi=128$ the excess is still $0.04$ to $0.07$ over $k=8$ through $12$. The maximum gaps between consecutive bond dimensions exceed tolerance, yet individual angles can look stable. At $k=12$ the estimates at $\chi=32$ and $64$ are $0.081$ and $0.083$. At $\chi=128$ the estimate falls to $0.042$, while the five comparison values are all within $0.007$ of zero.

The discrepancies concern our simple-update implementation. We did not vary the frequency of BP gauging, so we cannot separate its effect from finite bond dimension or other implementation differences. Without an exact interior grid we cannot rank the five curves by accuracy.

\section{Discussion}
A short plateau can reflect shared truncation error. Whether the user encounters it depends on the starting budget, the increments and the number of available comparisons. Even the apparently safe group of 19 agreements at large cap ratios adds little information once we condition on depth. All 19 come from a depth at which the larger runs already meet the target. Reporting the schedule, the coverage and the errors among accepted estimates together makes this selection visible.

Cross-method agreement has two distinct uses here. When light-cone BP is accurate throughout, one could simply use its estimate. When full-lattice BP and the capped calculation both sometimes fail, their disagreement can warn against trusting the Pauli result. The price is lost coverage. We do not know how often two inaccurate methods would agree at greater depths.

Earlier studies identified the risk of apparent convergence~\cite{begusic2024fast,gharibyan2025practical,kim2026pado}. Exact references expose cases that even the largest available run would leave unresolved. At $T=10$ the two largest caps agree within tolerance, yet only the smaller one is accurate. The lost norm flags this case, but a limit calibrated at one tolerance can admit failures at another. Small norm loss alone cannot certify a particular expectation value~\cite{panades2026portc}.

A method that already meets the target gives a useful baseline for any diagnostic. For $\langle Z_{62}\rangle$, light-cone BP at $\chi=32$ met the tolerance through ten steps in about two core-minutes. If only this observable is required, the cost of the check should be compared with that of computing the answer directly. Bond dimensions and term counts alone do not measure comparable work across methods.

At $T=11$ the best contraction order we found requires intermediate tensors of $2^{43}$ entries before slicing and roughly $10^{17.5}$ operations per angle. This estimate limits our present approach on one workstation. More efficient orders or different algorithms could extend the reference grid.

\section{Limitations}
\label{sec:limitations}
\begin{itemize}
\item The exact values stop at $T=10$. Beyond that depth, including all of Section~\ref{sec:twenty}, every statement here is a comparison between approximations, and Table~\ref{tab:exact} shows such comparisons can mislead already at $T=7$.
\item The reference uses floating-point arithmetic and an MPS singular-value cutoff of $10^{-16}$ where applicable. Alternative splits check two angles at $T=7$, three at $T=8$ and four each at $T=9$ and $10$ (Section~\ref{sec:exact}). Only $T=9$ also has a published full-grid comparison at these depths.
\item Two near-endpoint $\chi=64$ MPS jobs did not complete. The MPS errors quoted for $\chi=64$ are maxima over its completed angles.
\item At equal nominal $\chi$, the two MPS implementations differ by $0.032$--$0.038$ at tested $T=6$ points. Bond dimension alone is not a portable accuracy label.
\item The first-stop and pairwise counts reuse runs at six depths of one circuit. They describe the tested schedules. The additional starting caps and full-lattice checks are exploratory. The $1\%$ lost-norm limit was calibrated at $\varepsilon=0.02$ and admits errors at $\varepsilon=0.01$.
\item The comparison with the threshold-based code of Refs.~\cite{begusic2023fast,spdcode} covers four thresholds. Runtimes were measured on a shared machine, and the two codes differ in implementation as well as in truncation rule, so Table~\ref{tab:spd} compares two programs and does not isolate either design choice.
\item Gate-order and long-time results apply to simple update with BP readout and no BP regauging during evolution. The measurement environment remains approximate even with untruncated bonds. At $T=10$ we checked that limit at seven angles on site 62.
\item Discarded $\ell_1$ coefficient mass is a rigorous upper bound on the error but exceeds it by four orders of magnitude or more in the median.
\item The results cover a single 127-qubit topology and fixed $\theta_J=-\pi/2$. Exact values reach $T=10$ for $\langle Z_{62}\rangle$ only; for $\langle Z_{53}\rangle$ and $\langle Z_{26}\rangle$ they stop at $T=9$, come from one split, and were tested against two Pauli caps and one threshold. The only weight-two observable is a nearest-neighbor $ZZ$ product on one edge, tested from $T=5$ to $8$. Its two deepest grids have no second exact calculation. The gate-order checks target three selected angles.
\end{itemize}

\section{Summary}
We provide numerically exact reference grids for $\langle Z_{62}\rangle$ through ten steps and checks on two additional sites and a nearest-neighbor pair at shallower depths. Three successive estimates can agree while the returned answer is far outside tolerance. Changing the starting budget or requiring another method to agree alters both the number of mistakes and the number of answers returned. The reference data and scoring code allow other stopping rules to be compared on the same grids.

\begin{table*}[!t]
\centering
\small
\raggedright
\begin{tabular}{p{0.17\textwidth}p{0.78\textwidth}}
\toprule
Item & Value \\
\midrule
Local machine & Apple M2 Max, 12 CPU cores (8 performance, 4 efficiency), 32\,GB RAM, macOS \\
Software & Python 3.10.9; NumPy 1.26.4, Numba 0.61.2, Qiskit 2.4.1, Qiskit Aer 0.17.1 (\texttt{requirements.txt}) \\
Parallelism & independent $(\theta_h,\text{cap})$ jobs in 16--20 single-threaded worker processes; per-job times below are single-process \\
Sparse Pauli, $B=10^5$ & median 64\,s, max 108\,s per angle, $T=1$--$20$ \\
Sparse Pauli, $B=10^6$ & median 63\,min, max 71\,min per angle, $T=1$--$20$ \\
Truncation rule & merge duplicates, drop $|c|\le10^{-10}$, keep the $B$ largest $|c|$, after every qubit of each $RX$ layer and after each $RZZ$ layer \\
MPS, $\chi=64$ (Aer) & up to 4.5\,min per $(\theta_h,T)$ point (hardest: $T=24$, 127-qubit cone); $T\le10$ sweep 12\,CPU-min total \\
Local MPS ref. & $T=5$, $\chi=512$--$4096$, all 17 angles: 12\,s total; $T=6$: $\sim$20\,min per point at $\chi=512$, 2.6\,h at $\chi=1024$ \\
Exact reference & $T=7$, $(4,3)$ grid, about 5 core-minutes. The $(3,4)$ checks took 108 and 73 core-seconds at $k=7,8$. At $T=8$ the $(4,4)$ grid took 72 core-hours and $(5,3)$ took 1.3 hours per check. At $T=9$ the $(3,6)$ grid took 3.5 core-hours. At $T=10$ the $(3,7)$ grid took 19 core-hours plus 6 for the order search. \\
BP tensor network & $\chi=16$, $32$, $64$, all 17 angles through $T=10$: 0.03, 0.24, 2.4 core-hours; at most 12\,min per angle at $\chi=64$. $\chi=128$, 15 interior angles: 15 core-hours, at most 83\,min per angle. $T=20$, all 17 angles: 0.9 core-hours at $\chi=32$, 7.9 at $\chi=64$; nine angles at $\chi=128$: 62 core-hours, at most 8.3\,h per angle \\
Light-cone qubits & 4, 7, 13, 19, 31, 40, 54, 65, 81, 92 at $T=1$--$10$; 114 at $T=12$; 127 from $T=14$ \\
Cloud & BlueQubit \texttt{mps.gpu}: $\chi=256$--$1024$ spot checks; $\chi=512$ checks, 9 points, \$4.08 total. BlueQubit \texttt{mps.cpu}, $T=6$: $\sim$55\,min per point at $\chi=1024$, $\sim$6\,h at $\chi=2048$, no charge \\
Peak memory & sparse Pauli: 0.45\,GB at $B=10^5$, 1.4\,GB at $B=10^6$; MPS $\chi=64$: 0.2\,GB \\
\bottomrule
\end{tabular}
\caption{Resource ledger. BP timings use process CPU time. The other timings use elapsed time as recorded by the respective drivers. Peak memory is the maximum resident set size, re-measured on the same machine at $\theta_h=0.98$ (the hardest angle); the re-runs reproduced the released values exactly.}
\label{tab:resources}
\end{table*}

\section*{Note added}
A separate Floquet Ising experiment on heavy-hex geometries up to 74 qubits reports that, in its late-cycle regime, sparse Pauli-path simulations remain strongly truncation dependent~\cite{leviatan2026prethermal}. Its circuit and observables differ from ours, so it provides context rather than a quantitative check on the depths reported here.

\begin{acknowledgments}
The author acknowledges BlueQubit for providing access and execution time on their CPU- and GPU-based quantum simulation systems. This work received no specific funding.

\section*{Author contributions}
RdR directed the study, chose the research question and study design, and is responsible for the manuscript and results. Claude Code (Anthropic; Claude Sonnet~5, Claude Fable~5.2 and Claude Opus~5.5) assisted with the simulation and analysis code and its tests, and with drafting and editing. OpenAI Codex GPT 6.3 Astra assisted with the literature review, implementation and execution of additional simulations, numerical checks, analysis of stopping rules, figure preparation and manuscript revision. The author reviewed and edited all text and reviewed and tested all code, against exact statevector simulation for $T\le 4$, exact stabilizer simulation at the two Clifford angles (Appendix~\ref{sec:resource-def}) and the published $T=9$ values of Ref.~\cite{begusic2024fast}.

\end{acknowledgments}

\section*{Data availability}
The original single-site benchmark and simulation code are available at \url{https://github.com/rmsreis/kicked-ising-classical-limits} and archived as v1.0.0 at \url{https://doi.org/10.5281/zenodo.25340684}. The stopping analysis, gate-order study and two-site results are subsequent additions. The accompanying archive \nolinkurl{simulation_code_and_data.zip} includes \texttt{src/stopping.py}, \texttt{src/extension\_runs.py} and their JSON outputs. The file \texttt{results/stopping.json} includes the first decisions for all feasible starting caps, the per-angle threshold replay and the full-lattice BP comparisons. The exact values for $T=1$ to $10$ at the 17 angles are collected in one file, \texttt{results/exact\_reference\_q62.csv}, with a script that scores any set of estimates against them; the published $T=9$ values of Ref.~\cite{begusic2024fast} are kept alongside for comparison. The published $T=20$ values in Table~\ref{tab:twenty} come from the data repositories released with Refs.~\cite{begusic2024fast,tindall2024efficient}. Those of Ref.~\cite{tindall2024efficient} are not redistributed here and can be downloaded from \url{https://github.com/JoeyT1994/BP-TNS-Data}. The repository also holds the outputs of the threshold-based runs of Section~\ref{sec:others} and the driver that produced them; the code they call is that of Ref.~\cite{spdcode} and is not redistributed.

\appendix

\section{Resources and validation}
\label{sec:resource-def}
The two workstation settings are a Pauli cap $B=10^5$ and an MPS bond dimension $\chi=64$. These are algorithmic parameters, not interchangeable measures of compute cost. Table~\ref{tab:resources} reports measured runtime and memory on the local machine; the $10^6$-term Pauli tier and cloud MPS calculations serve as higher-resource comparisons, not as part of the workstation comparison.

The tests in the accompanying archive cover exact agreement on small systems, agreement on the real heavy-hex topology for $T\le 4$, and consistency of the Clifford $RZZ$ lookup table with Qiskit's gate matrix. On the real topology, exact statevector simulation, sparse Pauli propagation, and MPS agree to better than $10^{-6}$ in the tested low-depth cases. The two Clifford endpoints are exactly simulable at any depth; we use them as zero-error checks and as fallback references where Aer's MPS backend proved unstable.

\section{Two workstation settings in detail}
\label{sec:results}
\begin{table}[!htb]
\centering
\footnotesize
\setlength{\tabcolsep}{2pt}
\begin{tabular}{lcccccc}
\toprule
 & $T=5$ & $6$ & $7$ & $8$ & $9$ & $10$ \\
\midrule
Pauli $B=10^5$, error & 0.0030 & 0.0085 & \textbf{0.037} & 0.019 & \textbf{0.063} & \textbf{0.036} \\
MPS $\chi=64$, error & 0.0060 & \textbf{0.093} & \textbf{0.226} & \textbf{0.319} & \textbf{0.307} & \textbf{0.327} \\
MPS, $\chi=64$ vs.\ $32$ & 0.021 & 0.068 & 0.072 & 0.024 & 0.046 & 0.050 \\
\bottomrule
\end{tabular}
\caption{The two workstation settings for $\langle Z_{62}\rangle$: maximum error against the exact values, and the largest difference between the $\chi=64$ and $\chi=32$ MPS runs. Bold errors exceed $\varepsilon=0.02$. The Pauli maximum is over all 17 angles and the MPS maxima are over the completed ones. Through $T=4$ every entry is below $10^{-4}$.}
\label{tab:results}
\end{table}

Table~\ref{tab:results} gives the errors of the two settings. Through $T=4$ the $10^5$ cap is inactive: the largest expansion has $2{,}774$ terms. Both settings meet the tolerance at $T=5$. At $T=6$ the two differ by $0.102$ at $\theta_h\approx0.98$, more than $2\varepsilon$, so at least one of them must be wrong there, and the exact values show it is the MPS, which is too high by more than $0.02$ at six of its completed angles. The Pauli cap fails at $T=7$, where its values are too low, and at $T=9$ and $10$, where they are too high. The $\chi=64$ MPS error stays near $0.3$ from $T=8$ on.

The difference between the $\chi=64$ and $\chi=32$ runs first exceeds $\varepsilon$ at $T=5$, at $\theta_h=1.08$, one step before the $\chi=64$ run fails. There $\chi=64$ gives $0.1337$ and $\chi=32$ gives $0.1543$ against an exact $0.1293$: the gap comes mostly from the smaller run. From $T=7$ on the opposite happens, and the gap is at most a third of the $\chi=64$ error.

Aer's MPS backend crashed on every attempt at $\chi=64$ for $\theta_h\in\{1.3744,1.4726\}$, both near the Clifford endpoint $\theta_h=\pi/2$. The reported Aer MPS maxima at $\chi=64$ use only completed angles.

\begin{table*}[!t]
\centering
\small
\setlength{\tabcolsep}{5pt}
\begin{tabular}{cc|c|ccc|cc|cc|c}
\toprule
 & & & \multicolumn{3}{c|}{BlueQubit MPS} & \multicolumn{2}{c|}{local Aer MPS} & \multicolumn{2}{c|}{sparse Pauli} & MPS \\
$T$ & $\theta_h$ & exact & $\chi{=}512$ & $1024$ & $2048$ & $\chi{=}512$ & $1024$ & $B{=}10^6$ & $B{=}10^5$ & $\chi{=}64$ \\
\midrule
5 & 0.785 & 0.5194 & 0.5194 & -- & -- & 0.5194$^{*}$ & 0.5194$^{*}$ & 0.5194 & 0.5184 & 0.5195 \\
5 & 1.080 & 0.1293 & 0.1295 & -- & -- & 0.1293$^{*}$ & 0.1293$^{*}$ & 0.1277 & 0.1320 & 0.1337 \\
6 & 0.982 & 0.1862 & 0.2260 & 0.2031 & 0.1918 & 0.1929 & 0.1875 & 0.1819 & 0.1777 & 0.2794 \\
6 & 1.080 & 0.0912 & 0.1423 & 0.1180 & 0.1030 & 0.1040 & -- & 0.0901 & 0.0842 & 0.1836 \\
6 & 1.178 & 0.0378 & 0.0856 & 0.0673 & 0.0538 & 0.0531 & -- & 0.0342 & 0.0401 & 0.1086 \\
7 & 0.884 & 0.2939 & 0.3879 & -- & -- & -- & -- & 0.2834 & 0.2586 & 0.4720 \\
7 & 0.785 & 0.4699 & 0.5091 & -- & -- & -- & -- & 0.4607 & 0.4331 & 0.5698 \\
8 & 0.785 & 0.4713 & -- & -- & -- & -- & -- & 0.4934 & 0.4761 & 0.6465 \\
8 & 0.884 & 0.2760 & 0.4169 & -- & -- & -- & -- & 0.2872 & 0.2619 & 0.5534 \\
9 & 0.687 & 0.6318 & 0.6557 & -- & -- & -- & -- & 0.6406 & 0.6946 & 0.7182 \\
10 & 0.687 & 0.5459 & -- & -- & -- & -- & -- & 0.5163 & 0.5772 & 0.6695 \\
\bottomrule
\end{tabular}
\caption{Values of $\langle Z_{62}\rangle$ at eleven selected depths and angles: the exact values of Section~\ref{sec:exact}, high-bond-dimension MPS from two implementations, the sparse-Pauli tiers, and the workstation MPS ($\chi=64$). $^{*}$Unchanged at the reported precision from $\chi=512$ to $4096$. At $T=6$ every MPS sequence decreases with $\chi$ toward the exact value, and BlueQubit at $\chi=2048$ matches local Aer at $\chi=512$ to within $0.0012$. In the $T=10$ row the two Pauli caps lie on opposite sides of the exact value, the larger cap farther from it; no high-bond-dimension MPS was run at that depth.}
\label{tab:ground-truth}
\end{table*}

\section{Discarded mass and lost norm}
\label{sec:mechanism}
The Pauli simulation records \texttt{dropped\_mass}, the sum of the absolute coefficient magnitudes discarded over all truncation events up to a given depth. This quantity is an upper bound on the error of the truncated expectation value. Let truncation event $k$ remove the operator $\delta_k$. The layers applied after it are unitary conjugations, which are linear and preserve the operator norm, so the final error operator is the sum of the evolved $\delta_k$ and
\begin{equation}
\begin{aligned}
\bigl|\langle Z_{62}\rangle_B-\langle Z_{62}\rangle_{\rm exact}\bigr|&\le\sum_k\|\delta_k\|\\
&\le\sum_k\|\delta_k\|_{\ell_1}=\texttt{dropped\_mass},
\end{aligned}
\label{eq:bound}
\end{equation}
where $\|\delta_k\|_{\ell_1}$ is the sum of the absolute values of the Pauli coefficients of $\delta_k$, which bounds its operator norm because every Pauli string has norm one. Later truncations act on the retained operator and enter as their own $\delta_k$. An $RX$ layer can increase the $\ell_1$ norm of an evolved $\delta_k$ by up to $\sqrt2$ per affected qubit, but its operator norm does not change, which is why the bound survives the non-Clifford layers.

Across all 1632 cap, angle and depth combinations from $T=5$ to $10$ we found no violation allowing $10^{-6}$ for numerical error. Among cases with both error and discarded mass above $10^{-6}$, the median bound-to-error ratio at each depth ranges from about $2\times10^4$ to $1.1\times10^5$. At $T=5$ the discarded mass exceeds two for 147 of the 240 interior cap--angle combinations, including at least one angle for every cap. Even the million-term run discards up to $77$ while its maximum error is $0.0029$. At $\varepsilon=0.02$ the bound certifies all caps from $3000$ upward through $T=4$ and none on the full $T=5$ grid.

A second quantity is available at no extra cost. Unitary evolution preserves the normalized Frobenius norm of the operator, so the sum of the squared Pauli coefficients stays at $1$ until truncation removes some of it. We write $\lambda=1-\sum_P c_P^2$ for the lost fraction after the final step. Refs.~\cite{begusic2024fast,panades2026portc} use the retained norm as a convergence diagnostic for compressed operators, and Ref.~\cite{panades2026portc} notes that a large loss certifies a large operator error while a small loss guarantees nothing about one expectation value. With exact values for 16 caps at six depths we can measure how it behaves here. Over the $1270$ combinations of cap, angle, and depth $T=5$ to $10$ where truncation is active ($\lambda>10^{-9}$), $188$ are outside the tolerance, and the smallest $\lambda$ among them is $0.011$. Accepting a result when $\lambda\le0.01$ therefore admits none of them; it accepts $409$ results, whose largest error is $0.019$, and rejects $673$ that were within the tolerance. Raising the limit to $0.03$ admits $13$ failures. The $1\%$ limit sits just below the first failure, so it is a calibration on this circuit and not a certificate. Section~\ref{sec:convergence} tests it on two qubits where it was not fitted.

A small $\lambda$ is informative here; its size beyond that is not. The Spearman correlation between $\lambda$ and the true error is $0.80$, $0.76$, $0.45$, $0.26$, $0.07$, and $0.01$ at $T=5$ to $10$, and that of \texttt{dropped\_mass} is $0.69$, $0.65$, $0.39$, $0.18$, $0.04$, and $-0.06$. By $T=9$ neither quantity ranks the runs by error.

Ref.~\cite{shao2025characterizing} bounds a different quantity, the top-$K$ truncation error in normalized Hilbert--Schmidt norm, through the operator stabilizer R\'enyi entropy, with no reference to a discarded-$\ell_1$ sum.

\section{High-bond-dimension MPS against the exact reference}
\label{sec:ground-truth}
Before the exact reference was available, we tested the $10^6$-term Pauli tier with MPS calculations at higher bond dimension, using local Qiskit Aer and BlueQubit cloud backends. The exact values now show how far those sequences were from converged. At $T=5$, local Aer is unchanged at the displayed precision from $\chi=512$ to $4096$ on the full angle grid and agrees with the exact reference to $10^{-10}$. The $10^6$-term Pauli results differ from it by at most $0.0029$, and the tested BlueQubit $\chi=512$ values by at most $3\times10^{-4}$.

At $T=6$, identical nominal bond dimensions do not yield identical accuracy across backends. BlueQubit's $\chi=512$ results lie $0.032$--$0.038$ above local Aer's at the three tested angles, and $0.040$--$0.051$ above the exact values; a BlueQubit CPU check reproduces a GPU result at $\theta_h=1.18$ to four decimals, so the discrepancy need not be a CPU-versus-GPU effect. BlueQubit results decrease as $\chi$ rises, and at $\chi=2048$ they match local Aer at $\chi=512$ to within $0.0012$ at those angles. Both are still $0.006$--$0.016$ above the exact values. Different internal site orderings could explain the backend difference; we have not tested it.

The $T=6$ sequences had not converged. The last bond-dimension increase still changed the values by $0.005$--$0.015$, and the best of them remain up to $0.016$ above the exact result; only the local $\chi=1024$ point at $\theta_h=0.98$ comes within $0.0012$. Agreement between two backends at different bond dimensions, to $0.0012$ here, was therefore not evidence of convergence. The $10^6$-term Pauli tier is closer to the exact values than any of these MPS runs at $T=6$, within $0.0043$ on the full grid. The single cloud $\chi=512$ values at deeper points are all too high: by $0.039$ and $0.094$ at $T=7$, $0.141$ at $T=8$, and $0.024$ at $T=9$.

\bibliographystyle{apsrev4-2}
\bibliography{references}

\end{document}